\PassOptionsToPackage{unicode=true}{hyperref} 
\PassOptionsToPackage{hyphens}{url}
\documentclass[]{article}
\usepackage{lmodern}
\usepackage{amssymb,amsmath}
\usepackage{ifxetex,ifluatex}
\usepackage{fixltx2e} 
\ifnum 0\ifxetex 1\fi\ifluatex 1\fi=0 
  \usepackage[T1]{fontenc}
  \usepackage[utf8]{inputenc}
  \usepackage{textcomp} 
\else 
  \usepackage{unicode-math}
  \defaultfontfeatures{Ligatures=TeX,Scale=MatchLowercase}
\fi
\IfFileExists{upquote.sty}{\usepackage{upquote}}{}
\IfFileExists{microtype.sty}{%
\usepackage[]{microtype}
\UseMicrotypeSet[protrusion]{basicmath} 
}{}
\IfFileExists{parskip.sty}{%
\usepackage{parskip}
}{
\setlength{\parindent}{0pt}
\setlength{\parskip}{6pt plus 2pt minus 1pt}
}
\usepackage{hyperref}
\hypersetup{
            pdfborder={0 0 0},
            breaklinks=true}
\usepackage{longtable,booktabs}
\IfFileExists{footnote.sty}{\usepackage{footnote}\makesavenoteenv{longtable}}{}
\usepackage{graphicx,grffile}
\makeatletter
\def\maxwidth{\ifdim\Gin@nat@width>\linewidth\linewidth\else\Gin@nat@width\fi}
\def\maxheight{\ifdim\Gin@nat@height>\textheight\textheight\else\Gin@nat@height\fi}
\makeatother
\setkeys{Gin}{width=\maxwidth,height=\maxheight,keepaspectratio}
\ifx\paragraph\undefined\else
\let\oldparagraph\paragraph
\renewcommand{\paragraph}[1]{\oldparagraph{#1}\mbox{}}
\fi
\ifx\subparagraph\undefined\else
\let\oldsubparagraph\subparagraph
\renewcommand{\subparagraph}[1]{\oldsubparagraph{#1}\mbox{}}
\fi

\makeatletter
\def\fps@figure{htbp}
\makeatother

\date{}

\begin{document}

\textbf{Time-Series CCD Photometry of OR Andromedae: Confirmation of a
Photometric Period Near 3.0 Hours}

\vspace{0.5em}
Journal of the American Association of Variable Star Observers
(JAAVSO)

Volume 54, Number 2, December 2026

© 2026 The American Association of Variable Star Observers, All rights reserved.

Blake Crosby

Trident Technical College, 7000 Rivers Ave, North Charleston, SC 29406;
blake.crosby@tridenttech.edu

Submitted September 7, 2026; revised October 30, December 7, 2026; accepted December 8, 2026

\textbf{Abstract}

A total of 576 CCD observations of the cataclysmic variable OR
Andromedae (OR And) were obtained during five observing runs between
2026 June 19 and 2026 August 20 using Telescope 21 (T21) of the
iTelescope Network. Ensemble differential photometry yielded a dominant
photometric period of P=0.125231 ± 0.000007 d (3.005544 ± 0.000168 h).
The resulting phase-folded light curve exhibits a coherent modulation
with a peak-to-peak amplitude of approximately 0.20 mag. The measured
period confirms the dominant photometric period previously reported by
Barlow et al. (2022) and Bruch (2023), while differing from the value of
0.1359 d (3.26 h) currently listed in the AAVSO International Variable
Star Index (VSX). Harmonic pre-whitening of the dominant modulation
revealed residual variability near 0.1191 d (2.85857 h). The physical
origin of this residual signal remains uncertain.

\textbf{1. Introduction}

Cataclysmic variables (CVs) are interacting binary systems consisting of
a white dwarf accreting material from a Roche-lobe-filling companion
star. Photometric variability may arise from orbital motion, bright-spot
modulation, accretion-disk asymmetries, magnetic accretion processes,
and superhump phenomena. OR And was first reported as a variable by
Hoffmeister (1940). Downes (1986) independently identified OR And (KPD
2302+4910) as a likely cataclysmic variable during an ultraviolet-excess
survey. Its spectrum exhibited Balmer emission lines together with He II
$\lambda$4686 emission and a relatively flat Balmer decrement, indicating the
presence of a high-excitation accretion-powered emission region typical
of cataclysmic variables and inconsistent with a normal Be-star
spectrum. Long-term studies of OR And have shown that the system
undergoes extended high and low states characteristic of VY Scl-type
cataclysmic variables. Wenzel \& Häussler (1990) presented a long-term
light curve based on nearly 450 photographic plates and reported
alternating bright and low states, including several deep fading
episodes and a shorter low state lasting approximately 50 days.
Subsequent spectroscopic observations confirmed the presence of Balmer,
He II $\lambda$4686, and C III/N III $\lambda$4650 emission features and identified OR
And as a nova-like cataclysmic variable (Downes et al. 1995). More
recently, ultraviolet studies of cataclysmic variables classified OR And
as a nova-like system observed in a high state, where the accretion disc
dominates the observed spectrum (Pala et al. 2022). Barlow et al. (2022)
reported a photometric period of 0.125246 d from TESS observations.
Subsequently, Bruch (2023) interpreted the same signal as a negative
superhump and adopted an orbital period of 0.13569 d. The VSX catalog
lists a period of 0.1359 d (3.26 h) for OR And (Watson et al. 2006). The
relationship between these reported periods remains uncertain and
motivates further investigation. However, little recent time-series CCD
photometry appears to be available. The complex long-term behavior of OR
And makes continued photometric and spectroscopic study of the system
particularly valuable. The purpose of this investigation was to obtain
multi-night CCD photometry of OR And to confirm the dominant photometric
period and investigate possible additional variability.

\textbf{2. Observations}

Observations were obtained using iTelescope Telescope 21 (T21), a 0.43-m
PlaneWave CDK telescope equipped with an FLI-PL6303E CCD camera at the
Utah Desert Remote Observatory, Great Basin Desert, Beryl Junction,
Utah, USA. The campaign consisted of five observing runs spanning 62.1
days and 576 measurements. All observations were obtained through the
Astrodon luminance (L) filter installed on T21. This filter's broad
passband encompasses much of the visual wavelength range. Because the
effective wavelength depends on the combined telescope, detector,
filter, and source spectrum response, no single effective wavelength is
assigned. Exposure times and cadence were selected to optimize
signal-to-noise ratio while maintaining adequate temporal resolution for
time-series analysis.

Table 1. Observing Log

\begin{longtable}[]{@{}lll@{}}
\toprule
Date (UT) & JD Range & N Obs\tabularnewline
\midrule
\endhead
2026 Jun 19 & 2461210.784--2461210.882 & 103\tabularnewline
2026 Jun 24 & 2461215.816--2461215.954 & 149\tabularnewline
2026 Jul 11 & 2461232.711--2461232.871 & 89\tabularnewline
2026 Jul 26 & 2461248.820--2461248.921 & 98\tabularnewline
2026 Aug 20 & 2461272.731--2461272.856 & 137\tabularnewline
\bottomrule
\end{longtable}

\textbf{3. Photometric Reduction}

\textbf{3.1 Differential photometry}

Differential photometry was performed using MaxIm DL (Diffraction
Limited 2026). Ensemble differential magnitudes were computed using
comparison stars 143, 148, and 152, while star 138 served as an
independent check star. For each observation, the differential magnitude
of OR And was calculated as the instrumental magnitude of OR And minus
the arithmetic mean of the instrumental magnitudes of comparison stars
143, 148, and 152. These differential magnitudes were used for the
period analysis, Lomb-Scargle periodograms, and phase-folded light
curves presented in this study. Although the observations were obtained
through a luminance (L) filter, the comparison-star zero point was
established using catalog V magnitudes. Consequently, the resulting
measurements are reported as CV (clear-filter observations referenced to
V magnitudes), following common AAVSO practice. The nightly light curves
shown in Figure 1 are presented in CV magnitudes rather than
differential magnitudes. Corrupted measurements obtained at the end of
the 2026 June 19 observing run were excluded from the final analysis.

Table 2. Comparison and Check Stars

\begin{longtable}[]{@{}lllll@{}}
\toprule
AUID & Function & RA (J2000) & Dec (J2000) & V\tabularnewline
\midrule
\endhead
000-BLB-012 & Comp 143 & 23:04:40.80 & +49:27:34.79 &
14.314\tabularnewline
000-BLB-013 & Comp 148 & 23:04:38.73 & +49:27:58.81 &
14.813\tabularnewline
000-BLB-015 & Comp 152 & 23:04:45.20 & +49:27:49.63 &
15.195\tabularnewline
000-BLB-014 & Check 138 & 23:04:46.34 & +49:30:47.07 &
13.776\tabularnewline
\bottomrule
\end{longtable}

\textbf{3.2 Light curves}

\begin{longtable}[]{@{}ll@{}}
\toprule
\includegraphics[width=2.9188in,height=1.43575in]{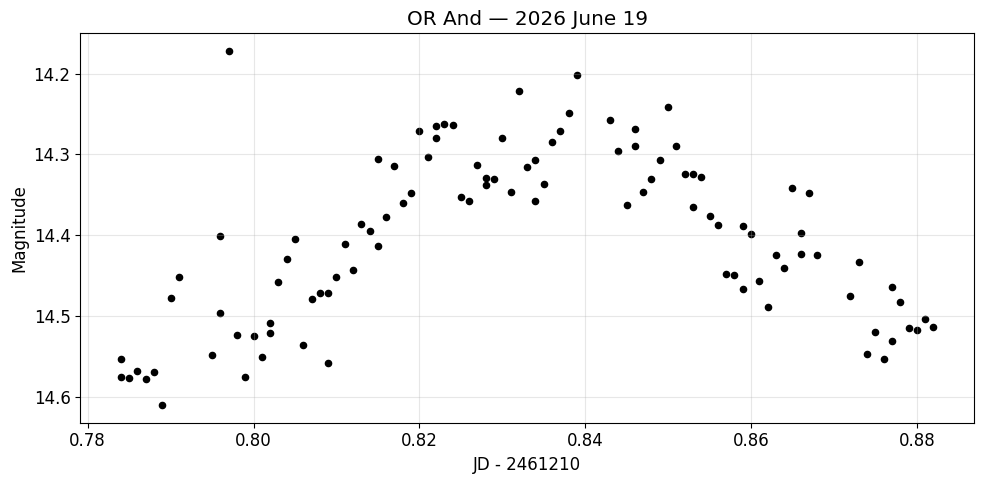}
&
\includegraphics[width=2.91537in,height=1.43542in]{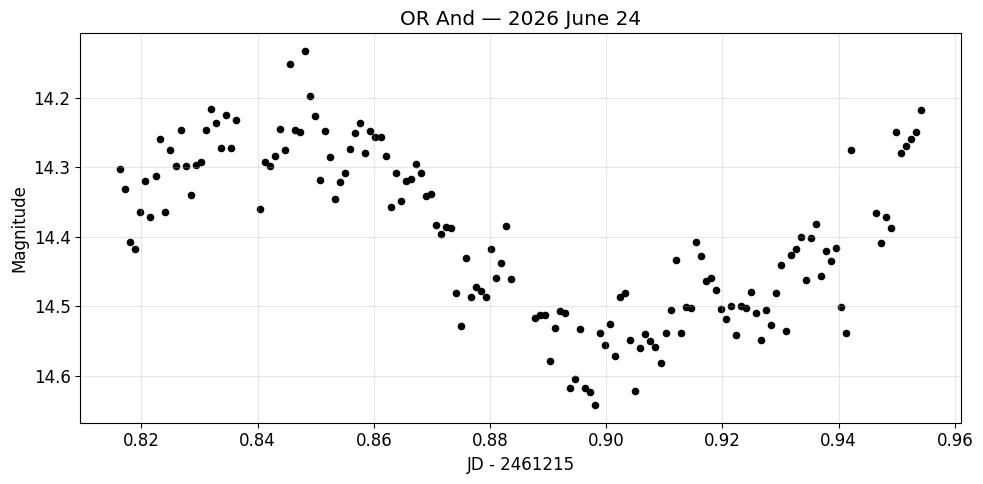}\tabularnewline
\midrule
\endhead
\includegraphics[width=2.91875in,height=1.43708in]{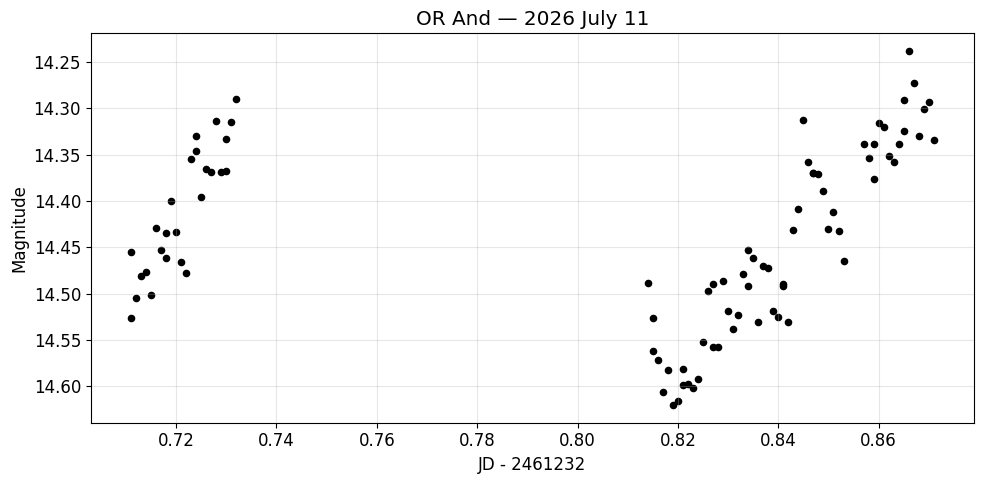}
&
\includegraphics[width=2.85135in,height=1.40257in]{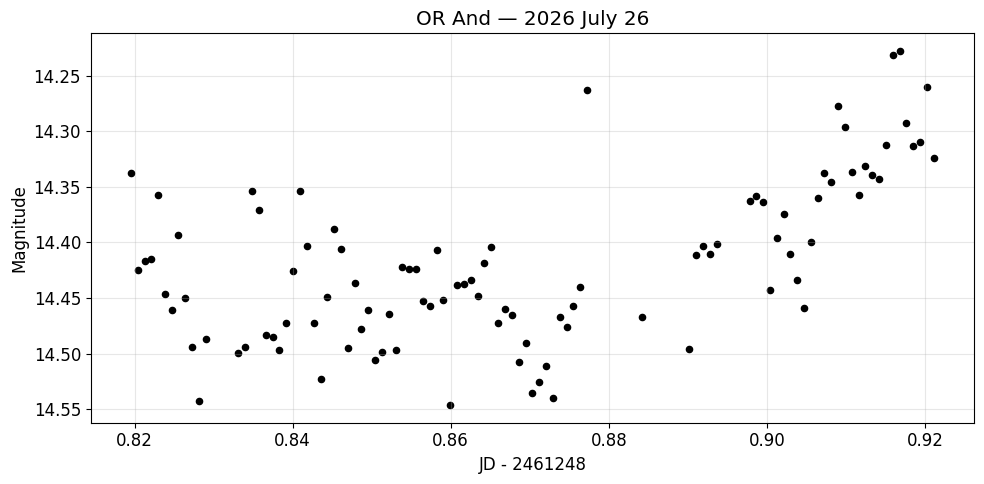}\tabularnewline
\includegraphics[width=2.934in,height=1.44595in]{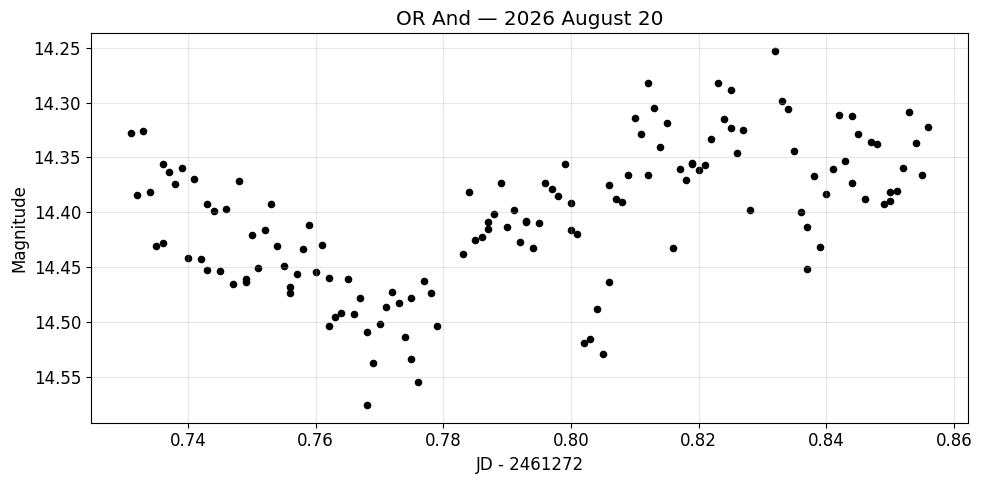}
&\tabularnewline
\bottomrule
\end{longtable}

\textbf{Figure 1. Individual nightly light curves of OR Andromedae
plotted in CV magnitudes referenced to the ensemble comparison-star zero
point. These light curves were used to estimate the epochs of maxima and
minima used in the ephemeris analysis.}

\textbf{4. Period Analysis}

\textbf{4.1 Periodogram}

The combined dataset was analyzed using the Lomb--Scargle method (Lomb
1976; Scargle 1982). The analysis yielded a dominant photometric period
of P = 0.125253 ± 0.000004 d (3.006072 ± 0.000090 h) as shown in Figure
2. Uncertainties were derived from 1000 bootstrap realizations, where
the quoted uncertainty reflects the width of the bootstrap distribution
around the dominant periodogram peak.

\includegraphics[width=3.73258in,height=2.30435in]{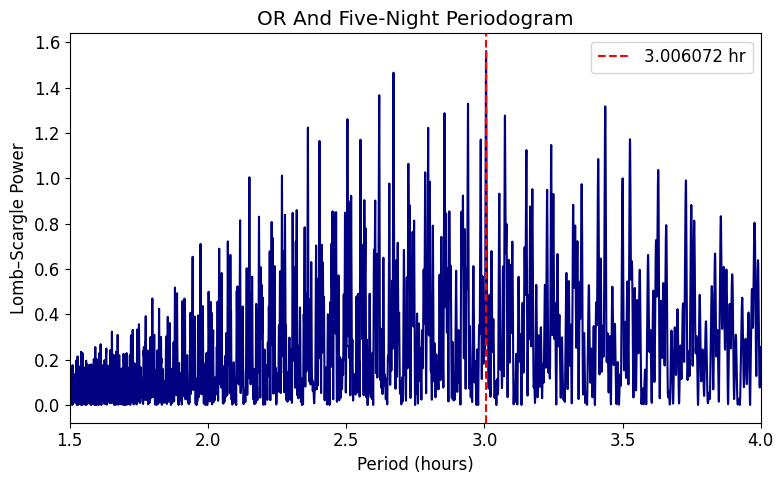}

Figure 2. Lomb--Scargle periodogram of the complete five-night dataset.
The dominant peak occurs at P = 3.006072 h in agreement with the periods
reported by Barlow et al. (2022) and Bruch (2023).

The strongest residual peak occurs near 2.85857 h, although several
peaks of comparable strength remain present after harmonic
pre-whitening, as shown in Figure 3. Consequently, the quoted
uncertainty should be interpreted as the precision of the dominant
period determination rather than a complete characterization of all
variability present in the system.

\includegraphics[width=4.09614in,height=2.42688in]{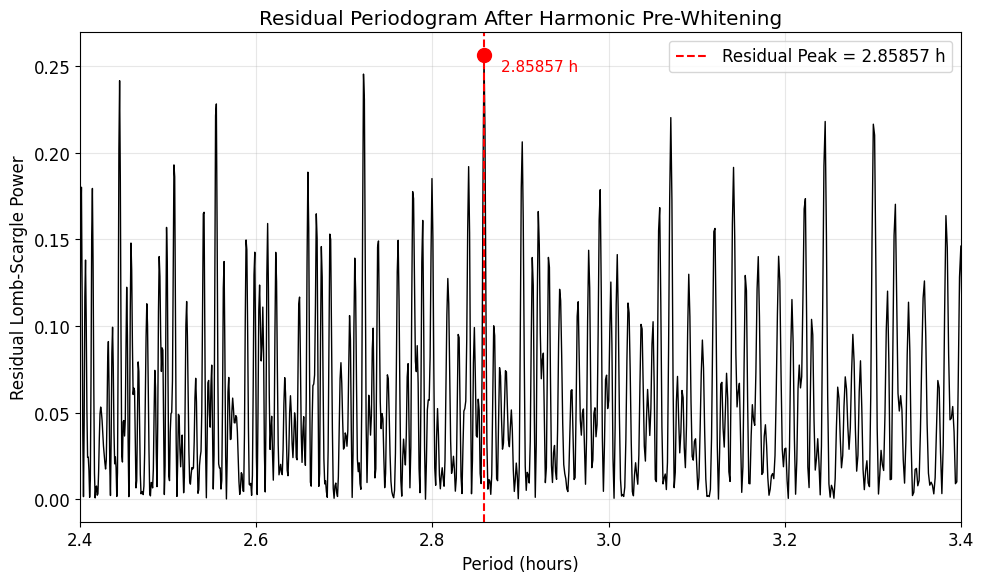}

Figure 3. Residual Lomb--Scargle periodogram following harmonic
pre-whitening of the dominant signal. The strongest residual peak is
located near 2.85857 h, although several peaks of comparable strength
remain present.

\textbf{4.2 Times of Maximum and Minima and Ephemeris}

Times of maximum and minimum light were examined by selecting
observations in the immediate vicinity of each extremum and fitting a
second-order polynomial using a least-squares procedure. The vertex of
the fitted polynomial provided the adopted epoch of maximum or minimum
light. Extrema occurring near the boundaries of an observing run or
lacking adequate coverage on both sides were excluded. The measured
times of extrema are listed in Table 3.

Table 3. Epochs of Maximum and Minimum Light used for the ephemeris
determination

\begin{longtable}[]{@{}llll@{}}
\toprule
\textbf{Date} & \textbf{HJD (max or min)} & \textbf{E} &
\textbf{(O-C)}\tabularnewline
\midrule
\endhead
2026 Jun 19 & 2461210.838 & 0 & -0.0037\tabularnewline
2026 Jun 24 & 2461215.848 & 40 & -0.0029\tabularnewline
2026 Jun 24 & 2461215.920 & 40.5 & +0.0065\tabularnewline
2026 Jul 11 & 2461232.820 & 175.5 & +0.0002\tabularnewline
2026 Jul 26 & 2461248.850 & 303.5 & +0.0006\tabularnewline
2026 Aug 20 & 2461272.770 & 494.5 & +0.0024\tabularnewline
2026 Aug 20 & 2461272.829 & 495 & -0.0022\tabularnewline
\bottomrule
\end{longtable}

where \emph{E} is the cycle number. A linear least-squares fit HJD vs. E
yielded the ephemeris:

\begin{equation}
HJD\textsubscript{max} = 2461210.8417 (21) + 0.125231 (7) \cdot E
\end{equation}

The standard deviation of the O-C residuals is 0.00377 days (5.43
minutes), indicating that the individual maxima and minima are
consistent with a coherent periodic modulation over the 62-day
observational baseline.

\textbf{5. Light curve analysis}

The phase-folded light curve for the dominant period is shown in Figure
4. For visualization purposes, the phase-folded light curves were
divided into 20 equal phase bins. The red points shown in Figure 4
represent the mean differential magnitude within each bin, while the
error bars correspond to the $1\sigma$ standard deviation of the measurements
contained in each bin. The modulation is coherent across all observing
runs, approximately sinusoidal in shape, and exhibits an amplitude of
roughly 0.2 mag. No deep eclipses are visible. The scatter about the
phase-folded waveform is consistent with the short-timescale photometric
variability commonly observed in cataclysmic variables.

\includegraphics[width=4.70356in,height=2.57008in]{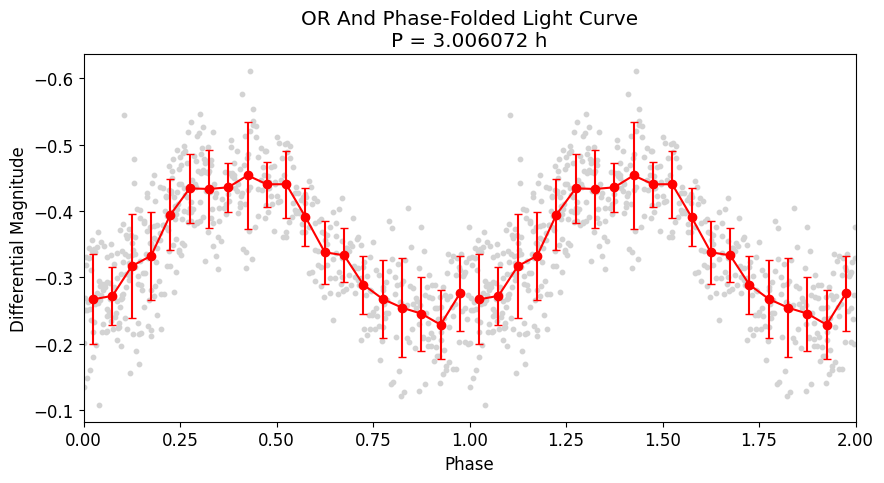}

Figure 4. Phase-folded light curve at P = 3.006072 h. Gray points
represent individual observations, and red points are phase-bin averages
with 1-sigma error bars.

\textbf{6. Conclusions}

The linear ephemeris period of OR And derived in the present study, P =
0.125231 ± 0.000007 d (3.005544 ± 0.000168 h), is in excellent agreement
with the dominant period obtained from the Lomb--Scargle analysis. This
period also agrees closely with the value reported by Barlow et al.
(2022). However, Bruch (2023) interpreted the approximately 0.12524 d
modulation as a negative superhump and adopted an orbital period near
0.13569 d. The present photometric observations alone do not permit a
definitive distinction between these interpretations. The agreement
between the present measurements and the independent results of Barlow
et al. (2022) and Bruch (2023) confirms the persistence of the 0.12525 d
photometric modulation. Time-resolved spectroscopy would provide an
independent determination of the orbital period through radial-velocity
measurements and help establish whether the 3.005544 h signal represents
the orbital period of the system. A residual signal near 2.85857 h
remains after harmonic pre-whitening. Additional multi-night time-series
photometry would be valuable for determining whether the 2.85857 h
residual signal strengthens with further observations or proves to be
residual alias structure. The long-term low states reported by Wenzel \&
Häussler (1990) and discussed by Downes et al. (1995) indicate that OR
And exhibits behavior characteristic of VY Scl-type nova-like variables.
Given the known VY Scl-type behavior of OR And and the possibility that
the dominant photometric modulation may not correspond directly to the
orbital period, continued photometric monitoring and spectroscopic
observations are encouraged.

\textbf{Acknowledgements}

We acknowledge with thanks the variable star observations from the AAVSO
International Database contributed by observers worldwide and used in
this research. The author also acknowledges the iTelescope Network.

\textbf{References}

Barlow, B. N., et al. 2022, \emph{Astrophys. J.}, 928, 20.

Bruch, A. 2023, \emph{Mon. Not. Roy. Astron. Soc.}, 525, 1973.

Downes, R. A. 1986, \emph{Astrophys. J.}, 307, 170.

Downes, R. A., et al. 1995, \emph{Astron. J.}, 110, 1824--1837

Hoffmeister, C. 1940, \emph{Astron. Nachr.} \emph{-- Astron. Abh.}, 10,
2

Lomb, N. R. 1976, \emph{Astrophys. Space Sci.}, 39, 447.

Pala, A. F. et al., 2022, \emph{Mon. Not. Roy. Astron. Soc.}, 510,
6110--6132

Scargle, J. D. 1982, \emph{Astrophys. J.}, 263, 835.

Watson, C., Henden, A. A., \& Price, A. 2006, The International Variable
Star Index (VSX), Society for Astronomical Sciences Annual Symposium,
25, 47.

Wenzel, W., \& Häussler, K. 1990, \emph{Inf. Bull. Var. Stars}, 3432.

\end{document}